\documentclass[smallextended,referee,envcountsect]{svjour3}
\smartqed
\usepackage{graphicx}
\usepackage{amsmath,amssymb}
\journalname{JOTA}

\begin{document}
\sloppy

\title{Existence and Computation of Optimal Packet Action Probability Policies for Multihop Networks}

\author{Brandon~T.~Van Over \and Edwin~K.~P.~Chong \and Ali~Pezeshki}

\institute{Brandon T. Van Over, Corresponding author \at
              Department of Electrical and Computer Engineering \\
              Colorado State University \\
              Fort Collins, CO 80523, USA\\
              bvanover@colostate.edu
           \and
              Edwin K. P.~Chong \at
              Department of Electrical and Computer Engineering \\
              Colorado State University \\
              Fort Collins, CO 80523, USA\\
              edwin.chong@colostate.edu
           \and
              Ali Pezeshki \at
              Department of Electrical and Computer Engineering \\
              Colorado State University \\
              Fort Collins, CO 80523, USA\\
              ali.pezeshki@colostate.edu
}

\date{Received: date / Accepted: date}

\maketitle

\begin{abstract}
We study a packet scheduling problem for multihop wireless networks with unreliable links, where we impose the condition that packets have an environment state and flow-dependent time-till-deadline by which they need to reach their destination before being dropped from the network. The problem is formulated as a constrained Markov decision process that maximizes the long-run weighted average reward from delivered packets subject to average energy constraints at each node. We generalize an earlier model by letting the link success probabilities, the available transmission-energy levels, the delivery rewards, the time-till-deadline of each arriving packet, and the arrival distributions be functions of a finite-state Markov chain with a single positive recurrent class. We first show that an optimal stationary randomized policy exists whenever a feasible policy exists. Rather than working with the Lagrangian as in previous work, we use a rate-matching argument: For each stationary randomized policy, there exists a decentralized policy, choosing each packet's action using only the packet's remaining time-till-deadline, its location, and the current environment state, that matches the long-run average rate of every action in every environment state, obtains the same objective function value, and is feasible whenever the original policy is, so an optimal decentralized policy exists. Finally, we derive a linear program whose solution yields this policy.
\end{abstract}

\keywords{Packet scheduling \and Constrained Markov decision processes \and Wireless networks \and Delay guarantees in networks \and Linear programming}
\subclass{90C40 \and 90B18 \and 90B36 \and 90C05}

\section{Introduction}

Systems such as networks of robots on a production line, fleets of autonomous vehicles, and constellations of satellites in orbit rely on communicating information to one another reliably within strict deadlines \cite{URLLCSurvey2025}. The narrow, highly directional laser beams that satellites use to relay information to one another over multiple hops experience little interference, so it is a reasonable approximation to model their transmissions as interference-free. Even so, satellite motion and pointing jitter can cause transmissions to fail and link quality to change over time \cite{LaserISL2021,Dabiri2025}. Satellites also run on limited energy, stored in batteries that recharge only while their solar panels are in sunlight \cite{EclipseAwareRouting2025}, so the energy available for each transmission is constrained and varies over time. Therefore, models of packet scheduling in such multihop networks must include varying deadlines and unreliable links whose quality varies over time.

Foundational work on scheduling in such networks seeks to maximize throughput, that is, the long-run average rate at which packets are delivered to their destination nodes \cite{Tass,Lin1,Lin2,EryilmazSrikant2006}. Stability guarantees that every packet is eventually delivered, but not when, and back-pressure policies can incur large delays \cite{ying2010combining}. However, the model in \cite{Tass} does not account for situations in which packets must be delivered to their destination by a fixed deadline, nor for time-varying link quality, variable transmission energy levels, or differing rewards for different kinds of packets. Various solutions have been proposed to maximize the rate at which packets are delivered to their destinations by their deadlines, a measure called the delivery ratio in \cite{HouBorkarKumar2009} and timely throughput in \cite{8485769}, for both single-hop and multihop networks; we review them in detail below.

In this paper, we revisit, in a Markov-modulated setting, the problem studied in \cite{8485769}: optimally scheduling packets with hard deadlines over multihop networks with unreliable links. Singh and Kumar model the problem as a constrained Markov decision process (CMDP). They prove in Theorem~1 of \cite{8485769} that an optimal \textit{decentralized} solution exists, in which the policy schedules each packet's transmissions individually and independently of the other packets in the network. Then, in Theorem~2 of \cite{8485769}, they present a linear program (LP) to tractably compute the optimal decentralized policy. In our model, link success probabilities, available energy levels at which to transmit packets, delivery rewards, time-till-deadlines, and arrival distributions all vary with an underlying finite-state Markov chain. Such variation has been studied before in special cases: arrival rates that vary randomly over time \cite{FischerMeierHellstern1993}, channel quality that changes over time \cite{WangMoayeri1995,NeelySupittayapornpong2009,TsanikidisGhaderi2023}, available energy that depends on time \cite{Ozel2011}, and rewards that change with external conditions \cite{Ornee2023}.

\textbf{Main Contributions: } We first prove that an optimal stationary randomized policy, which is not necessarily decentralized, exists for our generalized problem. Then, we demonstrate that for any stationary randomized policy, there is a packet action probability (PAP) policy with the same objective function value that is feasible whenever the original policy is. We also provide an LP to compute our optimal PAP policy (OPP) that is smaller than the LP to compute the optimal stationary randomized policy in \cite{Altman1991}. More specifically, we make the following contributions in this paper:

\begin{enumerate}
    \item We generalize the problem in \cite{8485769} to the Markov-modulated setting described above (Section~\ref{sec: New Assumptions}).
    \item For our generalized problem, we show in Section~\ref{sec: Main Results} that an optimal stationary randomized policy exists whenever a feasible policy exists, by verifying the conditions of \cite{Altman1991} for the MDP whose state includes the environment state.
    \item Using a different method of proof than \cite{8485769}, we show in Section~\ref{sec: Main Results} that every stationary randomized policy has a corresponding PAP policy with the same objective function value that is feasible whenever the original policy is. The proof is elementary: it uses the ergodic theorem and rate-matching arguments instead of the Lagrangian dual, and so does not require the Lagrange multipliers (``prices'') of \cite{8485769}.
    \item We construct an LP, different from that of \cite{8485769}, and give a complete proof that the policy recovered from its solution is optimal (Theorem~\ref{thm: LPopt}).
    \item The significantly smaller computation time of our LP than the LP of \cite{Altman1991} is demonstrated via a series of experiments using a family of line networks in Section~\ref{sec: Experiments}.
\end{enumerate}

\section{Prior Work}

In \cite{HouBorkarKumar2009}, clients send packets to a single access point over unreliable links, where each client's transmissions succeed with a fixed probability. At the start of each period, one packet is generated for each client; a packet not delivered within its period expires and is removed from the system. Each client requires a minimum delivery ratio: a lower bound on the long-run fraction of its packets delivered within their periods. The authors give a necessary and sufficient condition for a set of requirements to be feasible and show that two largest-debt-first policies are feasibility optimal: they meet the requirements of every feasible set of clients. Singh, Hou and Kumar \cite{SinghHouKumar2013} show that under the maximum weighted debt first policy, each client's debt grows no faster than $\sqrt{2t\log\log t}$ almost surely, so the requirements are met on almost every sample path. Hou \cite{Hou2014} continued this work, allowing time-varying channels, different deadlines for different clients, and varying transmission rates, and derived feasibility optimal policies for some of these cases. In the more general setting of Kang et al. \cite{KangWangJaramilloYing2013}, with general interference and one-hop traffic, algorithms such as largest-deficit-first are analyzed and lower bounds are given for their efficiency ratio, the fraction of the feasible region that a policy is guaranteed to support. Also allowing interference, Tsanikidis and Ghaderi \cite{TsanikidisGhaderi2020} propose randomized scheduling algorithms with provable efficiency ratios. This efficiency ratio was analyzed further for fading channels with hard deadlines and unreliable links in \cite{TsanikidisGhaderi2023}, where arrivals and transmission success evolve according to an unobserved finite-state Markov chain. Related single-hop work considers time-varying channels with power constraints \cite{Tang2020}, deadlines with power constraints \cite{LiuLiuYingSrikant2021}, and timely-throughput optimal scheduling with prediction \cite{ChenHuang2018}.

Deng, Zhao and Hou \cite{DengZhaoHou2019} and Gu, Liu and Shen \cite{GuLiuShen2021} both consider multihop networks with hard per-slot capacity constraints on each link, reliable links, per-packet deadlines, and packets that arrive at their source nodes according to an arbitrary, unknown sequence. Both measure performance by a competitive ratio against the optimal offline schedule: Deng et al. formulate scheduling as an integer linear program and give an online algorithm together with a lower bound on the ratio any online algorithm can achieve, while Gu et al. give online algorithms whose ratios are asymptotically optimal in the maximum path length. 

In contrast, Tsanikidis and Ghaderi \cite{TsanikidisGhaderi2024} let packets of each flow arrive according to a stochastic process. Like Deng et al., they determine the routes along which packets are sent with an integer linear program, here over relative route schedules (the sequence of links each packet traverses), which also serves as the benchmark for performance; they give a randomized policy, computed from a linear program, that achieves a constant fraction of the benchmark when link capacities are large. Unreliable links enter only through a single fixed success probability per link. Jones and Modiano \cite{JonesModiano2024,JonesModiano2026} provide service guarantees for multihop wireless networks with deadlines under deterministic arrivals, and list extending their policy to unreliable links, changing wireless topologies, and stochastic traffic as future work. Other recent work on multihop deadline scheduling includes reinforcement learning for scheduling and routing \cite{HasanzadeZonuzy2020}, tight deterministic latency guarantees under stochastic arrivals \cite{XiaoSegmentEDF2024}, utility maximization under maximum delay constraints \cite{LiuZengChen2020}, and broadcasting real-time flows in integrated access and backhaul networks \cite{HasanzadeZonuzy2019}. Wang and Wang \cite{XinWang2024} consider deadline-constrained scheduling in multihop wireless mesh networks with interference, without unreliable links; they cast a mixed-integer formulation of the problem as a CMDP and apply a Lagrangian decomposition, but the resulting problems cannot be solved directly by CMDP methods, so they propose a distributed scheduling method based on policy gradients. Primal-dual methods for CMDPs in queue scheduling are developed in \cite{ChenDongWangZhang2026}. 

Singh and Kumar \cite{8485769} frame the multihop network problem with unreliable links and hard deadline constraints as a CMDP and, also using a Lagrangian decomposition, construct a linear program that determines a provably optimal decentralized scheduling policy. They also note that their analysis extends to the cases where link reliability, arrivals, and deadlines are Markov-modulated \cite[Sections~IV and XII]{8485769}. In the present work, we carry out this extension in full, with complete proofs, and extend it further to the case where the available energy levels and rewards are also Markov-modulated. Because our proofs of the PAP reduction and of the LP rely only on ergodicity and limiting arguments rather than on a Lagrangian decomposition, further generalizations of this kind are straightforward: each additional Markov-modulated quantity enlarges the LP by variables indexed by the corresponding state, while the structure of the LP and of the proofs is unchanged.

Before proving our main results, we introduce the notation and assumptions of \cite{8485769} in Section~\ref{sec: Notation} and the problem from \cite{8485769} in Section~\ref{sec: Problem Description}, and explain how we generalize it in Section~\ref{sec: New Assumptions}.

\section{Notation and Assumptions for the CMDP} \label{sec: Notation}
We first introduce the necessary notation and assumptions from \cite{8485769}, noting where Section~\ref{sec: New Assumptions} generalizes them. Let $V$ be the finite set of network nodes, and $\mathcal{L}$ be the set of directed edges $(v, w)$ for $v, w \in V$, referred to as \emph{links}. The multihop network is modeled by the directed graph $G = (V, \mathcal{L})$. Time is discrete, taking values in $\mathbb{N} = \{1,2,\ldots\}$, with each unit called a \emph{time slot}. Each packet entering the network is associated with a flow $f$ in the finite set of flows $F$, characterized by $(s_f, d_f, \tau_f)$, where $s_f$ is the source node, $d_f$ is the destination node, and $\tau_f$ is the \emph{time-till-deadline}; in Section~\ref{sec: New Assumptions} we replace $\tau_f$ with a time-till-deadline $\tau_f(y)$ that depends on the environment state $y$ in which the packet arrives. Upon successful delivery before its deadline, a packet yields a reward $\beta_f$, which in Section~\ref{sec: New Assumptions} may depend on the environment state. Packets can be transmitted over links at energy levels $e \in \mathcal{E}$, a set that in Section~\ref{sec: New Assumptions} may depend on the environment state, and the long term expected average (LTEA) energy used at any node $v \in V$ must not exceed $P_v$. In \cite{8485769}, $\rho_l(e)$ is an increasing function representing the transmission success probability over link $l$ at energy $e$, with $\rho_l(0) = 0$; in Section~\ref{sec: New Assumptions} this function is replaced by one that depends on the finite-state Markov chain with a single positive recurrent class.

 A \emph{packet type} $p$ is defined as $p =(f, v, s)$, indicating its flow $f$, current node $v$, and remaining time-till-deadline $s$. We denote by $N(p)$ the node where type $p$ resides. The \emph{network state} $X_t$ is a tuple of the number of packets of each type present in the network at time $t$. A \emph{packet action} for $(f, v, s)$ is a pair $(l, e)$ with $l=(v,\cdot)$ and $e \in \mathcal{E}$, and the actions available to a packet are indexed by $j$. Given a network state $X_t$, for each packet present in the network, there is a packet action selected. We call the collection of these actions the \emph{network action} for network state $X_t$. The set of all feasible network actions for a given network state $X_t$ will be denoted by $\mathcal{A}(X_t)$. A \emph{stationary randomized policy} $\pi$ maps $X_t$ to a fixed distribution over $\mathcal{A}(X_t)$ for all $t \in \mathbb{N}$. We denote by $X_t^{\pi}$ the network state evolving under the actions of the policy $\pi$. We let $\delta_f(t)$ be the number of packets of flow $f$ delivered to $d_f$ by a successful transmission in time slot $t$, and $e_l(t)$ be the energy spent on link $l$ at time $t$. Lastly, in \cite{8485769} packet arrivals for each flow are i.i.d., bounded per time slot, with a nonzero probability of zero arrivals per unit time; Section~\ref{sec: New Assumptions} replaces this with an environment-modulated arrival model.

\section{The Packet Scheduling Optimization CMDP}
\label{sec: Problem Description}

Using the notation above, we now describe our packet scheduling optimization problem. We consider a multihop network modeled by a directed graph $G = (V, \mathcal{L})$. An edge $(v, w) \in \mathcal{L}$ indicates that we can transmit packets from node $v$ to node $w$. Each transmission takes a single time slot. Packets of flow $f$ arrive at the source node $s_f$ according to a sequence that is i.i.d.\ across time slots and bounded per time slot, with a positive probability of no arrivals in each slot. Each packet has an associated deadline by which it must reach its destination node $d_f$ to receive the reward $\beta_f$. Our goal is to find a policy that maximizes the sum of the LTEA number of packets that reach their destination nodes multiplied by their respective rewards, subject to LTEA energy constraints at each node. We express the CMDP as:

\begin{align}
\underset{\pi}{\text{Maximize}} \quad & \lim_{T \to \infty} \frac{1}{T} \mathbb{E}\left [ \sum_{f}\sum_{t=1}^T\beta_f\delta_f(t)\right ] \label{eq:obj} \\
\text{subject to} \quad & \lim_{T \to \infty}\frac{1}{T} \mathbb{E}\left [ \sum_{t=1}^T\sum_{l = (v, \cdot)}e_l(t)\right ] \leq P_v \; \forall v \in V. \label{eq:constr}
\end{align}
For a general policy, these limits need not exist, in which case the objective is understood as a $\liminf$ and each constraint as a $\limsup$. Since we prove in Section~\ref{sec: Main Results} that an optimal stationary randomized policy exists, and these limits exist for every stationary randomized policy, we write $\lim$ throughout.

\section{New Assumptions}
\label{sec: New Assumptions}
For their main proofs in \cite{8485769}, the authors assume that the transmission success probabilities at each link depend only on the energy used, independent of time, that the set of energy levels $\mathcal{E}$ and the rewards $\beta_f$ stay fixed, and that every packet of flow $f$ arrives with the same time-till-deadline $\tau_f$. In the present paper, we assume that all the transmission success probabilities for all links, the energy levels available to send packets at, the rewards for packets reaching their destination, and the time-till-deadlines and arrival distributions all change according to a finite-state Markov chain $\{Y_t\}_{t=1}^{\infty}$ with a single positive recurrent class, state space $Y$ and transition probabilities $\mathbb{P}_{y'y}$. When $Y_t = y$, we call $y$ the \emph{environment state} at time $t$, and a transmission over link $l$ at energy $e$ succeeds with probability $\rho_l^y(e)$, where each $\rho_l^y$ is increasing with $\rho_l^y(0)=0$. We denote the unique stationary distribution of $\{Y_t\}$ by $\psi$; $\psi(y) > 0$ exactly when $y$ is in the recurrent class, and $\psi(y) = 0$ when $y$ is transient.

\textbf{Environment-dependent energy levels.} In environment state $y$, packets can be transmitted at energy levels $e \in \mathcal{E}(y)$, where each $\mathcal{E}(y)$ is a finite set with $0 \in \mathcal{E}(y)$; that is, not transmitting is possible in every environment state and uses no energy. For a packet type $p$, we let $J(p,y)$ index the actions available in environment state $y$: the pairs $(l,e)$ with $l = (N(p),\cdot)$ and $e \in \mathcal{E}(y)\setminus\{0\}$, together with the holding action $j = 0$, which uses zero energy. For $j = (l,e) \in J(p,y)$, we write
\[
\epsilon_j = e \quad \text{and} \quad q_j(y) = \rho_l^y\big(\epsilon_j\big)
\]
for the energy used and the transmission success probability of action $j$ in environment state $y$, with $\epsilon_0 = q_0(y) = 0$. Transmissions succeed independently of each other and of the past, each with probability $q_j(y)$. We write $J(p,w,y) \subseteq J(p,y)$ for the actions that transmit $p$ over link $(N(p),w)$.

\textbf{Environment-dependent rewards.} A packet of flow $f$ delivered by a successful transmission in slot $t$ yields the reward $\beta_f(Y_t)$, where $\beta_f : Y \to [0,\infty)$. A bounded random reward whose conditional mean given $Y_t = y$ is $\beta_f(y)$, and which is conditionally independent of the deliveries given $Y_t$, leads to the same results, since only expectations enter the proofs.

\textbf{Environment-dependent deadlines.} Let $B_f(t)$ be the number of packets of flow $f$ that arrive at $s_f$ in slot $t$. Given $Y_t = y$, the arrivals $B_f(t)$ of different flows are independent, each with a distribution that depends only on $f$ and $y$, and they are conditionally independent of all past arrivals, network states, actions, and environment states. Arrivals are bounded per time slot, and $\Pr\big(B_f(t) = 0 \mid Y_t = y\big) > 0$ for every flow $f$ and every $y \in Y$. Every packet of flow $f$ that arrives in environment state $y$ receives the time-till-deadline $\tau_f(y) \in \mathbb{N}$. We let $\bar{\tau}_f := \max_{y \in Y}\tau_f(y)$ and $\bar{\tau} := \max_f \bar{\tau}_f$, which are finite since $Y$ is finite. The external arrival rate into a source packet type $p = (f, s_f, s)$ in environment state $y$ is then
\[
\lambda_p(y) := \mathbb{E}[B_f(t) \mid Y_t = y]\,\mathbb{I}_{\{s = \tau_f(y)\}},
\]
which is zero if $s \neq \tau_f(y)$. Thus, in each environment state, the external arrivals of flow $f$ enter a single source type, $(f, s_f, \tau_f(y))$. The model of \cite{8485769} is recovered when the transmission success probabilities, the energy levels, the rewards, the time-till-deadlines, and the arrival distribution are all constant in $y$.

\textbf{Information and exogeneity.} We assume $Y_t$ is observed at the start of slot $t$, before actions are chosen, so that the action set $\mathcal{A}(X_t, Y_t)$ and the policy may depend on $Y_t$. The environment state evolves exogenously: the process $\{Y_t\}$ does not depend on anything in the network. Given $Y_t$, $Y_{t+1}$ is conditionally independent of $Y_1, \ldots, Y_{t-1}$ and of all network states, arrivals, actions, and transmission outcomes up to time $t$. Because the policy reacts to $Y_t$, the network state $X_t$ is in general \emph{not} independent of the environment process: the network depends on the environment, but the environment does not depend on the network. Accordingly, from here on the state of the network is the pair $(X_t, Y_t)$, the set of feasible network actions is $\mathcal{A}(X_t, Y_t)$, and a stationary randomized policy maps $(X_t, Y_t)$ to a fixed distribution over $\mathcal{A}(X_t, Y_t)$.

\textbf{Timing within a slot.} In each slot $t$, events occur in the following order. First, the environment state $Y_t$ is observed. Then the packets arriving during slot $t$ appear at their source nodes, each with time-till-deadline $\tau_f(Y_t)$. Third, during the same time slot, an action is chosen for each packet present, including the ones that have just arrived. Then, after each transmission succeeds or fails, a packet that is delivered to its destination obtains the reward and leaves the network. For the packets still in the network, their time-till-deadline decreases by one, and any packet with time-till-deadline zero is dropped from the network. In particular, a packet with one slot left still receives a transmission attempt, and dropping is automatic rather than an action taken by the policy.

\textbf{Generalized problem.} Under these assumptions, our goal is to find a policy that maximizes the sum of the LTEA number of packets that reach their destination nodes multiplied by their environment-dependent rewards, subject to LTEA energy constraints at each node. We express the generalized CMDP as:
\begin{align}
\underset{\pi}{\text{Maximize}} \quad & \lim_{T \to \infty} \frac{1}{T} \mathbb{E}\left [ \sum_{f}\sum_{t=1}^T\beta_f(Y_t)\delta_f(t)\right ] \label{eq:objgen} \\
\text{subject to} \quad & \lim_{T \to \infty}\frac{1}{T} \mathbb{E}\left [ \sum_{t=1}^T\sum_{l = (v, \cdot)}e_l(t)\right ] \leq P_v \; \forall v \in V, \label{eq:constrgen}
\end{align}
where the energy $e_l(t)$ spent on link $l$ in slot $t$ now takes values in $\mathcal{E}(Y_t)$.

\begin{remark}
A natural question is ``why not let the quantities that vary with an underlying Markov process depend on different Markov processes?'' This is a special case of our model. Suppose two quantities are governed by separate finite-state Markov chains $\{Y_t\}$ and $\{Z_t\}$, both evolving exogenously. Then the pair $\{(Y_t, Z_t)\}$ is a finite-state Markov chain on $Y \times Z$; if the two chains are independent, its transition probabilities are $\mathbb{P}_{y'y}\mathbb{P}_{z'z}$. Taking $(Y_t, Z_t)$ as the environment state recovers our setting, provided the pair has a single positive recurrent class. This condition is not automatic: if both chains are periodic with period two, the pair can have two recurrent classes. It holds, for example, when each chain has a single recurrent class and at least one of these classes is aperiodic. The same argument applies to any finite number of chains.
\end{remark}

\section{Main Results}
\label{sec: Main Results}
\subsection{Existence of an Optimal Stationary Randomized Policy}

We use results from \cite{Altman1991} that cover the case of MDPs whose objective function is the LTEA cost to prove that a stationary randomized optimal policy exists.

\begin{theorem} \label{thm:osr}
If the packet scheduling problem has a feasible policy, then it also has an optimal stationary randomized policy.
\end{theorem}
\textit{Proof} We apply the framework of \cite{Altman1991} to the MDP with state $(X_t, Y_t)$, which is a Markov chain under any stationary randomized policy because, given $Y_t$, the arrivals and the environment-state transition in slot $t$ are conditionally independent of the past. By our assumptions, the number of arrivals per time slot is bounded, and every packet is dropped at most $\bar{\tau}$ slots after it arrives. Thus, the number of packets in the network is strictly bounded, meaning the state space of $(X_t, Y_t)$ is finite. The state-dependent action sets $\mathcal{A}(x,y)$ are also finite, because each $\mathcal{E}(y)$ is finite as well as the number of edges from each node. Therefore, Altman's condition $(A0)$  is satisfied \cite{Altman1991}. We have seen that maximum packet capacities are bounded, and so both the delivery rewards $\beta_f(Y_t)\delta_f(t)$ and energy costs $e_l(t)$ are strictly bounded.

Because the arrival distributions are independent and each flow has a nonzero probability of zero arrivals for any state $y \in Y$, there is a strictly positive probability of zero arrivals across all flows for a period of $\bar{\tau}$ slots. Since $Y$ has a single positive recurrent class, from any environment state the chain enters that class in finite time with probability one. Combined with the positive probability of zero arrivals for $\bar{\tau}$ consecutive slots, this guarantees a nonzero probability path from any state $(x, y)$ to what we will designate as the empty network state $(\mathbf{0}, y^\ast)$, where $y^*$ may be any state in the recurrent class of $Y$, and the result will remain the same. Therefore, under any stationary randomized policy, there is a single positive-recurrent class containing $(\mathbf{0}, y^\ast)$ that satisfies conditions $(A1)$ and $(A1')$. Consequently, the expected time to return to $(\mathbf{0}, y^\ast)$ is finite $(A3)$, and the state-action frequencies are tight $(A2(u))$. Since all conditions $(A0)-(A3)$ are met and costs are bounded, we apply Theorem 2.8 and Corollary 5.4 of \cite{Altman1991} to conclude that if a feasible policy exists, an optimal stationary randomized policy exists.
\qed

\subsection{Existence of a PAP Policy}

Having demonstrated that an optimal stationary randomized policy exists, we now establish the existence and optimality of a PAP policy for the CMDP. Because the environment state changes, the problem is solved for each environment state $y$, and those per-state solutions together make up the policy for the whole network. We begin with the definition of a PAP policy. 

\begin{definition}
A PAP policy assigns, to each packet type $p$ in the network and each environment state $y \in Y$, a stationary probability distribution $\{\phi_{j,p}(y)\}_{j \in J(p,y)}$ over the actions available to $p$ in environment state $y$ that is independent of the wider network state.
\end{definition}

\begin{remark}
Such a policy is desirable because it requires solving for distributions on actions for each individual packet type and environment state pair $(p, y)$ rather than on the entire space of network actions. We will show later that every feasible stationary randomized policy has a corresponding PAP policy with the same objective function value. Given that the set of pairs $(p, y)$ is far smaller than the set of network states, we see that finding an optimal PAP policy is computationally simpler than finding an arbitrary optimal stationary randomized policy. 
\end{remark}

We first establish the expected values of attempted, successful, and failed transmissions. Let $a_{j,p}(X^{\pi}_t, y)$, $S_{j,p}(X^{\pi}_t, y)$, and $F_{j,p}(X^{\pi}_t, y)$ be the number of packets of type $p$ that are attempted, successfully transmitted, and failed to transmit under action $j$ at time $t$ on the event $Y_t = y$. Let $A_p(X^{\pi}_t, y)$ be the arrivals of type $p$, from both inside and outside the network. Since every packet's time-till-deadline decreases by one in each slot, every packet of type $p$ present in slot $t$ became type $p$ in that slot, so $A_p(X^{\pi}_t, y)$ is the number of type-$p$ packets present in slot $t$. When the context is obvious, we may shorten the above expressions to $a_{j,p}, S_{j,p}, F_{j,p}, \text{and } A_p$, respectively. 

\begin{lemma}\label{lem: prelim}
For any stationary randomized policy $\pi$ and any $j \in J(p,y)$, we have
\[
\mathbb{E}[S_{j,p}(X^{\pi}_t, y)] = q_j(y)\mathbb{E}[a_{j,p}(X^{\pi}_t, y)]
\]
and
\[
\mathbb{E}[F_{j,p}(X^{\pi}_t, y)] = (1-q_j(y))\mathbb{E}[a_{j,p}(X^{\pi}_t, y)],
\]
where $q_j(y) = \rho_l^y(\epsilon_j)$ is the transmission success probability of action $j$ in environment state $y$. Furthermore, if $\pi$ is a PAP policy taking action $j$ with stationary probability $\phi_{j,p}(y)$, then $\mathbb{E}[a_{j,p}(X^{\pi}_t, y)] = \phi_{j,p}(y)\mathbb{E}[A_p(X^{\pi}_t, y)]$.
\end{lemma}
\textit{Proof} Because transmission success is independent of the wider network state $X_t^\pi$, fixing $a_{j,p} = k$ yields a binomial distribution $\mathrm{Binom}(k, q_j(y))$ for successes. By the law of total expectation, $\mathbb{E}[S_{j,p}] = \mathbb{E}[\mathbb{E}[S_{j,p} \mid a_{j,p}]] = \mathbb{E}[q_j(y)a_{j,p}] = q_j(y)\mathbb{E}[a_{j,p}]$. Because failures are $F_{j,p} = a_{j,p} - S_{j,p}$, linearity of expectation yields the failure relation. Finally, for a PAP policy, the decision to take action $j$ depends solely on the packet and environment state. Fixing $A_p = k$ yields a binomial distribution $\mathrm{Binom}(k, \phi_{j,p}(y))$ for attempts, giving $\mathbb{E}[a_{j,p}] = \phi_{j,p}(y)\mathbb{E}[A_p]$.
\qed

Recall that $\psi(y)$ is the stationary probability of environment state $y$, let $Y_r = \{y \in Y : \psi(y) > 0\}$ denote the recurrent class, and let $N_T(y) = \{t \leq T : Y_t = y\}$. We define the LTEA arrival rate for packet type $p$ in state $y \in Y_r$ as
\[
L_p^{\pi}(y) = \lim_{T \to \infty}\frac{1}{|N_T(y)|} \sum_{t \in N_T(y)}A_p(X_t^{\pi}, y),
\]
and the LTEA action rate as
\[
R^{\pi}_{j,p}(y) = \lim_{T \to \infty}\frac{1}{|N_T(y)|} \sum_{t \in N_T(y)}a_{j,p}(X^{\pi}_t, y)
\]
for $j \in J(p,y)$. We adopt the convention $R^{\pi}_{j,p}(y) = 0$ for $j \notin J(p,y)$, so sums over actions in environment state $y$ may be taken over $J(p,y)$. Since $(X^{\pi}_t, Y_t)$, together with the actions chosen in slot $t$, forms a finite Markov chain with a single positive-recurrent class, the Ergodic Theorem \cite{ross} implies that these limits exist almost surely, are deterministic, and equal the corresponding stationary expectations; we use this throughout. Transient environment states are visited only finitely often, so they do not affect any long-term expected average; we therefore define these rates only for $y \in Y_r$.

\begin{lemma} \label{lem: success}
For any stationary randomized policy $\pi$ and environment state $y \in Y_r$,
\[
\lim_{T \to \infty}\frac{1}{|N_T(y)|}\sum_{t \in N_T(y)} S_{j,p}(X^{\pi}_t, y) = q_j(y)\,R^{\pi}_{j,p}(y).
\]
Consequently, the LTEA number of successful transmissions under action $j$ is $\sum_{y \in Y_r}\psi(y)\,q_j(y)\,R^{\pi}_{j,p}(y)$.
\end{lemma}
\textit{Proof} By Lemma~\ref{lem: prelim} and the Ergodic Theorem, the average over $N_T(y)$ converges to $q_j(y)R^{\pi}_{j,p}(y)$. Writing
\[
\frac{1}{T}\sum_{t=1}^T = \sum_{y \in Y}\frac{|N_T(y)|}{T}\,\frac{1}{|N_T(y)|}\sum_{t \in N_T(y)}
\]
and using $|N_T(y)|/T \to \psi(y)$, which is zero for $y \notin Y_r$, gives the second statement.
\qed

Let $\mathcal{D}_f = \{(f, v, s) : (v, d_f) \in \mathcal{L}\}$ be the set of flow-$f$ packet types one link away from $d_f$, and $J(p, d_f, y)$ be the set of actions sending $p$ over that link in environment state $y$.

\begin{proposition}\label{prop: objreward}
The objective function values of the CMDP under policies $\pi$ and $\pi'$ are equal if for each packet type $p \in \mathcal{D}_f$, environment state $y \in Y_r$, and action $j \in J(p, d_f, y)$ we have $R_{j, p}^{\pi}(y) = R_{j, p}^{\pi'}(y)$.
\end{proposition}

\textit{Proof} The objective function sums the LTEA delivered packets, weighted by the reward in the environment state of delivery,
\[
\mathbb{E}[\beta_f(Y_t)\delta_f(t)] = \sum_{p \in \mathcal{D}_f}\mathbb{E}\Big[\beta_f(Y_t)\sum_{j \in J(p, d_f, Y_t)} S_{j, p}(X^{\pi}_t, Y_t)\Big].
\]
Splitting according to the value of $Y_t$, on which $\beta_f(Y_t)$ is constant, and applying Lemma~\ref{lem: success} yields
\[
\sum_{f} \sum_{p \in \mathcal{D}_f} \sum_{y \in Y_r} \sum_{j \in J(p, d_f, y)} \psi(y) \beta_f(y) q_j(y)R^{\pi}_{j, p}(y).
\]
Since $\psi(y)$, $\beta_f(y)$, and $q_j(y)$ are known constants, matching the action rates $R_{j, p}^{\pi}(y) = R_{j, p}^{\pi'}(y)$ ensures the objective values agree.
\qed

\begin{lemma}\label{lem: LTEArate}
For a fixed packet type $p$ and environment state $y$, $L^{\pi}_p(y) = \sum_{j \in J(p,y)}R^{\pi}_{j,p}(y)$.
\end{lemma}

\textit{Proof} By packet conservation, every arriving packet must be assigned exactly one action available in the current environment state (including holding), meaning
\[
A_p(X_t^\pi, y) = \sum_{j \in J(p,y)} a_{j,p}(X_t^\pi, y).
\]
Taking the expected value and the LTEA limit directly yields the result.
\qed

\begin{lemma} \label{lem: eqnsoln}
The set of equations $\phi_{j,p}(y)L^{\pi}_p(y) = R^{\pi}_{j,p}(y)$ for $j \in J(p,y)$ has a valid probability solution if $L^{\pi}_p(y) = \sum_{j \in J(p,y)}R^{\pi}_{j,p}(y)$.
\end{lemma}

\textit{Proof} If $L^{\pi}_p(y) \neq 0$, then $\phi_{j,p}(y) = R^{\pi}_{j,p}(y)/L^{\pi}_p(y)$ provides a valid probability distribution on $J(p,y)$. If $L^{\pi}_p(y) = 0$, then $R^{\pi}_{j,p}(y) = 0$ for all $j$ by nonnegativity, and any distribution on $J(p,y)$ (e.g., holding with probability one) solves the equations.
\qed

\begin{lemma}\label{lem: policyprobs}
Let $\pi$ be a stationary randomized policy and $\pi'$ be a PAP policy. If $L^{\pi'}_p(y) = L_p^{\pi}(y)$ and $\pi'$ takes action $j \in J(p,y)$ in environment state $y$ with probability $\phi_{j,p}(y)$ such that $\phi_{j,p}(y)L^{\pi}_p(y) = R_{j,p}^{\pi}(y)$, then $R_{j,p}^{\pi'}(y) = R_{j,p}^{\pi}(y)$.
\end{lemma}

\textit{Proof} Substituting the expectation $\mathbb{E}[a_{j,p}] = \phi_{j,p}(y)\mathbb{E}[A_p]$ for the PAP policy $\pi'$ (Lemma~\ref{lem: prelim}) into the definition of $R_{j,p}^{\pi'}(y)$ and taking the limit yields $\phi_{j,p}(y)L^{\pi'}_p(y)$. Since $L^{\pi'}_p(y) = L^{\pi}_p(y)$, this evaluates to $\phi_{j,p}(y)L^\pi_p(y) = R^\pi_{j,p}(y)$.
\qed

\begin{lemma}\label{lem: failedtransm}
For any stationary randomized policy $\pi$ and environment state $y \in Y_r$,
\[
\lim_{T \to \infty}\frac{1}{|N_T(y)|}\sum_{t \in N_T(y)}\sum_{j \in J(p,y)} F_{j,p}(X^{\pi}_t, y) = \sum_{j \in J(p,y)}(1-q_j(y))\,R^{\pi}_{j,p}(y).
\]
Consequently, the LTEA number of packets of type $p$ that stay at node $N(p)$, either through a hold or a failed transmission, is $\sum_{y \in Y_r}\psi(y)\sum_{j \in J(p,y)}(1-q_j(y))R^{\pi}_{j,p}(y)$.
\end{lemma}

\textit{Proof} Identical to the proof of Lemma~\ref{lem: success}, with $F_{j,p}$ and $1-q_j(y)$ (Lemma~\ref{lem: prelim}) in place of $S_{j,p}$ and $q_j(y)$.
\qed

\begin{theorem} \label{thm: bigPAP}
For any stationary randomized policy $\pi$ for our network, there exists a PAP policy $\pi'$ with the same objective function value that is feasible whenever $\pi$ is.
\end{theorem}
\textit{Proof} By Lemmas~\ref{lem: LTEArate}, \ref{lem: eqnsoln}, and~\ref{lem: policyprobs}, for any node and packet type $p$, if the arrival rate $L_p(y)$ matches between a general policy $\pi$ and a PAP policy $\pi'$, setting $\phi_{j,p}(y) = R^\pi_{j,p}(y) / L_p(y)$ for $j \in J(p,y)$ ensures their action rates match ($R^{\pi'}_{j,p}(y) = R^\pi_{j,p}(y)$). Furthermore, matching action rates guarantees matching failure and success rates (Lemmas~\ref{lem: prelim} and~\ref{lem: failedtransm}).

For each environment state $y \in Y_r$, the external arrival rates $\lambda_p(y)$ into the source packet types $p = (f, s_f, s)$ are given by the arrival model and are therefore the same under $\pi$ and $\pi'$. For the maximal-deadline types $p = (f, s_f, \bar{\tau}_f)$ these are the only arrivals, so we rate-match these initial types for $\pi'$. Given that non-source nodes receive no packet types with maximal time-till-deadline, their rates are 0 for $s = \bar{\tau}_f$. Thus, we have established the base case for our induction. Now assume that for all packet types in the network with time-till-deadline $s+1$, and for each environment state in $Y_r$, the action rates of those match the policy $\pi$. The inflow rate for packets with time-till-deadline $s$ depends on (1) the external arrivals at the source node (assuming they are at the source node), (2) the rate of successful transmissions from adjacent nodes of packets with time-till-deadline $s+1$, and (3) the rate of packets with time-till-deadline $s+1$ that remain at node $N(p)$ due to a failed transmission or a hold. Rate 1 is the same as it is for $\pi$ by definition of the model, and rates 2 and 3 are equal to $\pi$ from our inductive hypothesis and applying Lemmas~\ref{lem: success} and~\ref{lem: failedtransm}. Because the inflow into $(p, y)$ involves rates from every single environment state, with transient states contributing nothing since $\psi(y') = 0$, we note that the environment state being independent of the policy guarantees that the LTEA inflow rate is equal to that of $\pi$. Given that the inflow rates are equal between $\pi'$ and $\pi$, we apply Lemmas~\ref{lem: LTEArate}, \ref{lem: eqnsoln}, and~\ref{lem: policyprobs} to conclude that there exist probabilities with which we could take each action to rate match $\pi$. Therefore, by induction, for every environment state $y \in Y_r$ and packet type $p$ with time-till-deadline $s = \bar{\tau}_f$ down to $s = 1$, we can obtain the same action rates as the policy $\pi$. In transient environment states, $\pi'$ may use any probabilities, since these states do not affect any long-term expected average.

By Proposition~\ref{prop: objreward}, matching action rates at nodes adjacent to destinations guarantees $\pi'$ achieves the exact same objective function value as $\pi$. Since the action rates are the same for each action, packet type, and environment state in $Y_r$, so is the LTEA energy used at every node, and hence $\pi'$ satisfies \eqref{eq:constrgen} whenever $\pi$ does.
\qed

\begin{corollary} \label{cor: corPAP}
    If there is a feasible policy for our network, then there is an OPP for the network, that is, a PAP policy that is optimal among all policies.
\end{corollary}

\textit{Proof} By Theorem~\ref{thm: bigPAP} every stationary randomized policy maps to a PAP policy with identical objective value that is feasible whenever the original policy is. By Theorem~\ref{thm:osr}, an optimal stationary randomized policy exists. The result follows.
\qed

\begin{remark}
The same arguments apply when the set of available energy levels depends on the packet type as well as the environment state, that is, when $\mathcal{E}(y)$ is replaced by a set $\mathcal{E}(p,y)$ for each packet type $p$ and environment state $y$. Only the action sets $J(p,y)$ change; the rate-matching argument of Theorem~\ref{thm: bigPAP} and the LP of Section~\ref{sec: LP} carry over with the variables $Q(j,p,y)$ indexed by these sets.
\end{remark}

\section{Linear Program}\label{sec: LP}
We now construct the LP whose solution yields the OPP. For a stationary randomized policy $\pi$, packet type $p$, environment state $y$, and action $j \in J(p,y)$, we define \[Q^{\pi}(j, p, y) = \lim_{T \to \infty}  \frac{1}{T}\sum_{t=1}^T\mathbb{E}[\mathbb{I}_{\{Y_t = y\}}a_{j, p}(X_t^{\pi}, Y_t)],\] where $\mathbb{I}_{\{Y_t = y\}}$ is the indicator function for environment state $y$.
By taking the limit and applying the Ergodic Theorem, we obtain the relation $Q^{\pi}(j, p, y) = \psi(y)R^{\pi}_{j, p}(y)$ for $y \in Y_r$, and $Q^{\pi}(j, p, y) = 0$ for transient $y$. Here $Q^{\pi}(j, p, y)$ is the rate for a given stationary randomized policy $\pi$, and $Q(j, p, y)$ is the variable for the LP.

\subsection{Objective Function}
We sum the number of packets reaching their destination over each flow and environment state, weighted by the environment-dependent rewards. Applying Lemma~\ref{lem: prelim} to the success rate and substituting $Q(j, p, y)$, the objective is:
\begin{equation}
    \sum_{f} \sum_{p \in \mathcal{D}_f} \sum_{y \in Y} \sum_{j \in J(p, d_f, y)} \beta_f(y)q_j(y)Q(j, p, y)
\end{equation}

\subsection{Energy Constraints}
The LTEA energy used at each individual node must be bounded. Recall that $\epsilon_j$ is the energy used by action $j$ in environment state $y$. Taking the limit of expected actions and substituting $Q(j, p, y)$ gives:
\begin{equation}\label{eq: LPenergy}
    \sum_{p = (\cdot, v, \cdot)} \sum_{y \in Y} \sum_{j \in J(p,y)} \epsilon_j Q(j, p, y) \leq P_v \quad \forall v \in V.
\end{equation}
Since each $\epsilon_j$ is a known constant, \eqref{eq: LPenergy} remains linear in $Q$.

\subsection{Flow Equations}
We derive a single flow equation that covers every packet type in the network. The arrival rates of these packets come from unsuccessful actions within the node, and successful actions from adjacent nodes. We therefore consider all packet types that can become type $p$ after a single action is applied to them, which we denote by $C(p)$. This set contains types both at node $N(p)$ and at its neighboring nodes. The only member of $C(p)$ at $N(p)$ itself is the same-node type with one more slot until its deadline, which becomes $p$ only through holding or a failed transmission; its contribution is captured by the failure term below. Successful transmissions into $N(p)$ are counted by summing over the actions $J(p', N(p), y')$ that send $p' \in C(p)$ to node $N(p)$; this set is empty for the same-node type, so no arrival is counted twice. For a transition from environment state $y'$ at time $t$ to state $y$ at time $t+1$, we equate the flow of arrivals to the flow of subsequent actions:
\begin{equation*}
\begin{split}
    & \Big(\sum_{\substack{p' \in C(p)\\ N(p') \neq N(p)}}\sum_{j \in J(p', N(p), y')}S_{j, p'}(X_t, Y_t) + \sum_{\substack{p' \in C(p)\\ N(p') = N(p)}}\sum_{j \in J(p', y')}F_{j, p'}(X_t, Y_t) \\
    &\quad + B_f(t+1)\,\mathbb{I}_{\{N(p) = s_f,\ s = \tau_f(y)\}}\Big)\mathbb{I}_{\{Y_t = y',\, Y_{t+1} = y\}} \\
    &\quad =\sum_{j \in J(p, y)}a_{j, p}(X_{t+1}, Y_{t+1})\mathbb{I}_{\{Y_t = y',\, Y_{t+1} = y\}}
\end{split}
\end{equation*}

In order to account for contributions to arrival rates from every possible environment state, we sum both sides over all values $y'$ and take the long-term expected average, which becomes, by using Lemma~\ref{lem: prelim} and exogeneity of $Y_t$, for every packet type $p$ and every $y \in Y$:
\begin{equation}\label{eq: master}
\begin{split}
    &\sum_{y' \in Y}\mathbb{P}_{y'y}\Big(\sum_{\substack{p' \in C(p)\\ N(p') \neq N(p)}}\sum_{j \in J(p', N(p), y')}q_j(y')Q(j, p', y') \\
    &\quad +\sum_{\substack{p' \in C(p)\\ N(p') = N(p)}}\sum_{j \in J(p', y')}(1-q_j(y'))Q(j, p', y')\Big) + \lambda_p(y)\psi(y) \\
    &\quad = \sum_{j \in J(p, y)}Q(j, p, y).
\end{split}
\end{equation}
The external arrivals are exogenous: their rate $\lambda_p(y)$ is fixed by the arrival model and does not depend on the policy. Since arrivals in slot $t+1$ have conditional mean $\lambda_p(y)$ given $Y_{t+1} = y$, the long-run average number of arrivals per slot counted only in slots with $Y_{t+1} = y$ is
\[
\lim_{T \to \infty}\frac{1}{T}\sum_{t=1}^{T}\mathbb{E}\big[B_f(t+1)\,\mathbb{I}_{\{Y_{t+1} = y\}}\big]\,\mathbb{I}_{\{s = \tau_f(y)\}} = \lambda_p(y)\psi(y).
\]
For two kinds of packet types, \eqref{eq: master} simplifies further, as shown below. For every other packet type, in particular a source-node type $p = (f, s_f, s)$ with $s < \bar{\tau}_f$, the constraint is \eqref{eq: master} itself.

\textbf{Case 1} ($p = (f, s_f, \bar{\tau}_f)$). The neighboring packet types and the packet types that come from holding and failed transmissions are both zero, because their source types would need time-till-deadline $\bar{\tau}_f + 1$:
\begin{equation}
    \lambda_p(y)\psi(y) = \sum_{j \in J(p, y)}Q(j, p, y).
\end{equation}

\textbf{Case 2} ($p = (f, v, s)$, $v \neq s_f$). In this case, because we are not at a source node, we do not have packets just arriving into the network at $v$. Therefore, the $\lambda_p(y)$ term is zero for all $y$. This results in the following equation:
\begin{equation}
\begin{split}
    &\sum_{y' \in Y}\mathbb{P}_{y'y}\Big(\sum_{\substack{p' \in C(p)\\ N(p') \neq N(p)}}\sum_{j \in J(p', N(p), y')}q_j(y')Q(j, p', y') \\
    &\quad +\sum_{\substack{p' \in C(p)\\ N(p') = N(p)}}\sum_{j \in J(p', y')}(1-q_j(y'))Q(j, p', y')\Big) \\
    &\quad = \sum_{j \in J(p, y)}Q(j, p, y).
\end{split}
\end{equation}

We require nonnegativity $Q(j, p, y) \geq 0$ for all variables. After solving the LP, the probability that action $j \in J(p,y)$ is taken for a packet of type $p$ in environment state $y$ is computed as:
\[\phi_{j,p}(y) = \frac{Q(j, p, y)}{\sum_{j' \in J(p, y)}Q(j', p, y)},\]
with any distribution on $J(p,y)$ (e.g., holding) when the denominator is zero, as in Lemma~\ref{lem: eqnsoln}.

The full LP is:
\begin{align*}
\underset{Q}{\text{Maximize}} \quad & \sum_{f} \sum_{p \in \mathcal{D}_f} \sum_{y \in Y} \sum_{j \in J(p, d_f, y)} \beta_f(y)\,q_j(y)\,Q(j, p, y) \\
\text{subject to} \quad & \sum_{p = (\cdot, v, \cdot)} \sum_{y \in Y} \sum_{j \in J(p,y)} \epsilon_j\, Q(j, p, y) \leq P_v \qquad \forall v \in V, \\
& \sum_{y' \in Y}\mathbb{P}_{y'y}\Big(\sum_{\substack{p' \in C(p)\\ N(p') \neq N(p)}}\sum_{j \in J(p', N(p), y')}q_j(y')\,Q(j, p', y') \\
& \qquad + \sum_{\substack{p' \in C(p)\\ N(p') = N(p)}}\sum_{j \in J(p', y')}(1-q_j(y'))\,Q(j, p', y')\Big) \\
& \qquad + \lambda_p(y)\,\psi(y) = \sum_{j \in J(p, y)}Q(j, p, y) \qquad \forall p,\ \forall y \in Y, \\
& Q(j, p, y) \geq 0 \qquad \forall p,\ \forall y \in Y,\ \forall j \in J(p,y).
\end{align*}

In the arguments made above, we have demonstrated part (i) of the following theorem. In what follows, we let $Q = \{Q(j,p,y)\}_{\forall j,p,y}$ be the set of long-term expected average rates for each action, packet type, and environment state. When we want to discuss the long-term expected average rates for a particular policy $\pi$, we write $Q^{\pi}$.

\begin{theorem}\label{thm: LPopt}
Suppose the packet scheduling problem has a feasible policy.
\begin{enumerate}
    \item[(i)] \emph{(Necessity.)} For every feasible stationary randomized policy $\pi$, the long-term expected average action rates $Q^{\pi}(j,p,y)$ for each $j$, $p$, and $y$ satisfy the LP, and the LP objective evaluated at $Q^{\pi}$ equals the objective value \eqref{eq:objgen} of $\pi$. In particular, $Q^{\pi}$ is a feasible solution for the LP whenever $\pi$ is a feasible policy for the CMDP.
    \item[(ii)] \emph{(Achievability.)} Let $Q^*$ be an optimal solution of the LP, and let $\phi$ be the PAP policy which takes action $j$ for packet $p$ while in environment state $y$ with probability
    \[
    \phi_{j,p}(y) = \frac{Q^*(j,p,y)}{\sum_{j' \in J(p,y)} Q^*(j',p,y)},
    \]
    where we choose any distribution on $J(p,y)$ when the denominator is zero. Then $\phi$ is a feasible policy and is the OPP.
\end{enumerate}
\end{theorem}
\textit{Proof} For part (ii), it suffices to show that $Q^* = Q^{\phi}$, because then $Q^{\phi}$ satisfies the LP, has the same objective function value as $Q^*$, and by part (i), at least the objective function value of any feasible policy. Let $Q^*(j,p,y)$ be a solution to the LP that produces an optimal value, and let $Q^{\phi}(j,p,y)$ be the rates of the policy recovered from $Q^*$. For a packet type $p$ with maximal time-till-deadline at the source node, the inflow is $\lambda_p(y)$, which is the same regardless of the policy. Then
\[
Q^{\phi}(j,p,y) = \psi(y)\,\phi_{j,p}(y)\,\lambda_p(y).
\]
Replacing $\phi_{j,p}(y)$ with $Q^*(j,p,y)/\sum_{j'}Q^*(j',p,y)$, note that the sum in the denominator equals $\psi(y)\lambda_p(y)$ in this source-node case by the Case 1 constraint, so they cancel, and we are left with $Q^*(j,p,y)$. So $Q^{\phi}(j,p,y) = Q^*(j,p,y)$.

If $\lambda_p(y) = 0$ or $y$ is transient, then in environment state $y$ there are no packets to apply actions to. Because they are nonnegative and their sum equals $\psi(y)\lambda_p(y)$ by the Case 1 constraint, we see that their individual values are zero. In this case, we choose any feasible distribution, because it will be multiplied by $\lambda_p(y)$ and in the end become zero.

Define, for $y \in Y_r$, $L^*_p(y) := \sum_{j \in J(p,y)} Q^*(j,p,y)/\psi(y)$. Assume that $Q^{\phi}(j,p,y) = Q^*(j,p,y)$ for time-till-deadline $s+1$. We relate time-till-deadline $s$ with time-till-deadline $s+1$ through the master equation. Since the master equation holds, substituting the values of $Q^{\phi}$ for the values of $Q^*$ on the left-hand side, the equation still holds. Since the right-hand side is written in terms of $Q^*$, and that sum equals $\psi(y)L^*_p(y)$, the left-hand side equals $\psi(y)L^*_p(y)$. Because we were able to substitute in $Q^{\phi}$, it also equals $\psi(y)L^{\phi}_p(y)$, which tells us that $L^{\phi}_p(y) = L^*_p(y)$. Therefore,
\[
Q^{\phi}(j,p,y) = \psi(y)\,\phi_{j,p}(y)\,L^{\phi}_p(y) = \psi(y)\,\frac{Q^*(j,p,y)}{\sum_{j'}Q^*(j',p,y)}\,L^*_p(y).
\]
The denominator cancels with $\psi(y)$ and $L^*_p(y)$, and we are left with $Q^*(j,p,y)$, as desired.

If the sum of the $Q^*(j,p,y)$ values is zero, as is the case for every transient $y$, then $L^*_p(y)$ is zero, so we can define our policy to be anything. Because $L^*_p(y)$ is zero, the value will still be zero, regardless of the chosen policy. Note that in Case 1, the transient states have $\psi(y) = 0$, so the sum of the $Q^*(j,p,y)$ for $y$ transient is $0$, which means all of those variables are $0$. By induction, and using the fact that the probability of transitioning from a recurrent state to a transient state is $0$, we get that all of the related transient variables are $0$.

Having established the inductive step, this holds for every time-till-deadline from $\bar{\tau}_f$ down to $s = 1$. Therefore, $Q^*(j,p,y) = Q^{\phi}(j,p,y)$ for all $j$, $p$, and $y$.
\qed

\section{Computational Experiments}\label{sec: Experiments}
In this section, we demonstrate the efficiency of computation of our linear program from the previous section compared to \cite{Altman1991}. We do so by considering a sequence of networks that grow in their number of nodes and links in a predictable way and then show the difference in speed in solving our LP compared to \cite{Altman1991}. Note that while \cite{8485769} had an LP with similar claims, their paper did not report any computations with their LP.

\subsection{Setup}

\begin{figure}[!htbp]
  \centering
  \includegraphics[width=\textwidth]{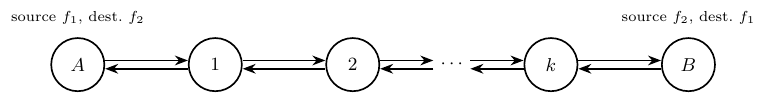}
  \caption{The line network with $k$ intermediate nodes used in the computations.}
  \label{fig: line topology}
\end{figure}

More specifically, we consider networks, shown in Fig.~\ref{fig: line topology}, with two nodes $A$ and $B$, where $A$ is the source node for flow $f_1$ and $B$ is the source node for flow $f_2$. The destination node of $f_1$ is $B$, and the destination node of $f_2$ is $A$. The networks are parameterized by their number of intermediate nodes $k$ between $A$ and $B$. Between any two neighboring nodes in the network are two links moving in opposite directions; each flow uses only one direction because packets may only be sent toward their destination. There are two environment states, $y_1$ and $y_2$, and they have the following transition probabilities: $\mathbb{P}_{y_1y_1} = 0.8$, $\mathbb{P}_{y_1y_2} = 0.2$, $\mathbb{P}_{y_2y_1} = 0.3$, $\mathbb{P}_{y_2y_2} = 0.7$. Every link succeeds with probability $0.8$ in $y_1$ and $0.4$ in $y_2$. Arrivals at both flows are at most one packet per time slot, with a probability $0.4$ of an arrival when the environment state is $y_1$, and $0.3$ in $y_2$ for flow $f_1$, and $0.3$ and $0.2$ respectively for $f_2$. We make the assumption that every incoming packet has time-till-deadline $\tau = k+1$ independent of the environment state, which is the minimum amount of time needed to move from $A$ to $B$ or $B$ to $A$. Every node $v$ has the same energy budget of $P_v = 0.5$.

The set of actions at each node is the same. Any packet can either be held at the node, or sent to the node that is closer to their destination node with energy $1$. If a packet from $f_1$ makes it to its destination in time, it earns 1 if the environment state is $y_1$ and $1.5$ if the environment state is $y_2$. A packet from flow $f_2$ earns a reward of $1$ in both. 

In the experiment below, we computed the optimal solution for the network described above for each $k$ from $0$ to $40$ using our LP, and for each $k$ from $0$ to $3$ using Altman's LP, and we timed how long was required to build the LP and compute the solution for both cases.

\subsection{Results}

\begin{figure}[!htbp]
  \centering
  \includegraphics[width=\textwidth]{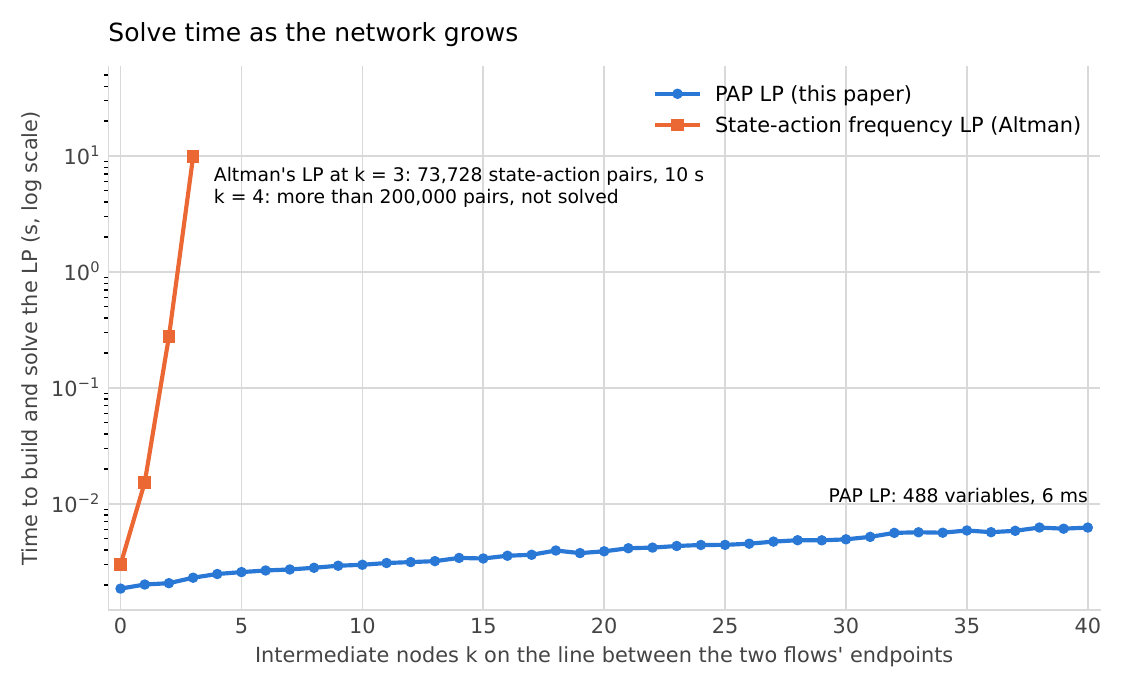}
  \caption{Time to build and solve the PAP LP and Altman's LP as the number of intermediate nodes grows.}
  \label{fig: timing}
\end{figure}
Fig.~\ref{fig: timing} shows a striking difference in performance between our LP and that of \cite{Altman1991}. Each LP was constructed and solved once for each $k$, and that single run was timed. In particular, at $k=4$ Altman's LP ran out of memory on the $7$\,GB machine used for these experiments, because its state-action pairs no longer fit in memory. For each added node, the number of state-action pairs increased by a factor of about $16$. Compare this with the time required to solve our LP. Our time required to build and solve began at $1.6$ milliseconds with no intermediate nodes, and by the time we reached 40 intermediate nodes that time only increased by $3.6$ milliseconds.

\section{Conclusions}

In this paper, we studied throughput maximization in multihop networks with hard deadlines and unreliable links when a finite-state Markov chain with a single positive recurrent class governs the link success probabilities, the available transmission energy levels, the delivery rewards, the time-till-deadline assigned to arriving packets, and the arrival distributions. The central observation is that matching the long-run average rate of each action, separately for each packet type and each environment state, preserves both the objective value and feasibility. This is why every environment-dependent quantity in the model can enter the analysis only as a known coefficient, and why the search for an optimal policy reduces to a linear program over packet types and environment states rather than over the full network state. Through a series of experiments using a family of line networks, we demonstrated that our LP is built and solved in a few milliseconds for networks with up to $40$ intermediate nodes, while the LP of \cite{Altman1991} ran out of memory at $4$ intermediate nodes. Given the decentralized nature of PAP policies, a potential future direction is setting up a network jamming game.

\section*{Declarations}
\textbf{Funding} This work is supported in part by the AFOSR under awards FA8750-20-2-0504 and FA9550-24-1-0326 and by the NSF under award CNS-2229469.

\textbf{Competing interests} The authors have no competing interests to declare that are relevant to the content of this article.

\textbf{Data availability} The code used to generate the results in this paper is available from the corresponding author on reasonable request.

\textbf{Use of AI tools} During the preparation of this work, the authors used Claude (Anthropic) for language editing, for suggesting wording for parts of the Introduction and Prior Work, for compiling and checking bibliographic entries, for formatting the manuscript in the journal's LaTeX template, and to summarize the authors' text when drafting the abstract and Conclusions. The authors reviewed and edited all output and take full responsibility for the content of the publication.

\bibliographystyle{spmpsci}
\bibliography{bib}

\end{document}